\pdfoutput=1
\documentclass[%
prb, twocolumn, superscriptaddress, floatfix
]{revtex4-2}

\usepackage{amsmath}
\usepackage{amssymb}
\usepackage[T1]{fontenc}
\usepackage{lmodern}
\usepackage{mathrsfs}
\usepackage{xcolor}
\usepackage{graphicx}
\usepackage{dcolumn}
\usepackage{bm}

\usepackage{hhline}

\begin{document}


\title{\textbf{Kinematic nonlinearity in the stray field of a rotating nanomagnet}}

\author{Julia Kharlan}
\affiliation{
Institute of Spintronics and Quantum Information, Faculty of Physics and Astronomy, Adam Mickiewicz University, Pozna\'n, Poland
}
\affiliation{
V. G. Baryakhtar Institute of Magnetism of the National Academy of Sciences of Ukraine, Kyiv, Ukraine
}
\affiliation{G. V. Kurdyumov Institute for Metal Physics of the National Academy of Sciences of Ukraine,  Kyiv, Ukraine}

\author{Kacper Brzuszek}
\affiliation{Independent Researcher, Prudnik, Poland}

\author{Jamal Berakdar}
\email[Corresponding author: ]{jamal.berakdar@physik.uni-halle.de}
\affiliation{Institut f\"ur Physik, Martin-Luther-Universit\"at Halle-Wittenberg, 06099 Halle, Germany}

\author{Jarosław W. Kłos}
\affiliation{
Institute of Spintronics and Quantum Information, Faculty of Physics and Astronomy, Adam Mickiewicz University, Pozna\'n, Poland
}


\begin{abstract}
Mechanical rotation and magnetization are coupled through the Barnett and Einstein–de Haas effects, which describe the induction of magnetization by mechanical rotation and, conversely, the generation of mechanical rotation by changes in magnetization. Here, we theoretically demonstrate that the mechanical rotation of a single-domain magnetic nanoparticle gives rise to an additional form of nonlinearity, which we term kinematic nonlinearity. It originates from the transformation of magnetization dynamics from the body-fixed to the laboratory reference frame, where the rotating magnetic stray field combines the internal magnetic motion with the mechanical rotation: the nonlinearity is not present in the rotating particle but is observed in the laboratory reference frame. The Barnett field, controlled by the rotation frequency, governs the transition between two distinct dynamical regimes: precession around an equilibrium direction and circulation of the magnetization around the rotation axis. In the laboratory reference frame, the interplay between magnetization dynamics and mechanical rotation generates a rich spectrum of combination frequencies in the stray field. The allowed frequency components are governed
by selection rules that follow from the $C_2$ symmetry of the particle and differ between the two regimes; they provide a way to identify the type of dynamical regime directly from the measured spectrum.
\end{abstract}

\maketitle


\section{\label{sec:intro}Introduction}

Mechanical rotation and magnetization dynamics are connected by the conservation of angular momentum. The Barnett and Einstein--de Haas effects are complementary manifestations of this connection: mechanical rotation induces magnetization~\cite{Barnett1915}, while a change in magnetization induces mechanical rotation~\cite{EinsteinDeHaas1915}. For a rigid, single-domain ferromagnet, this interplay is described by the Landau--Lifshitz equation coupled to the Euler equations of rigid-body rotation. In the body-fixed frame, mechanical rotation enters the magnetization dynamics through the Barnett field, proportional to the angular velocity~\cite{Matsuo2011}. Conversely, magnetic anisotropy tied to the lattice or to the particle shape allows the magnetization to exert a mechanical torque on the body~\cite{Melcher1972,Xu2020}. Renewed interest in these effects has been stimulated by direct measurements of Barnett fields~\cite{Chudo2014,ArabgolSleator2019} and by the observation of ultrafast Einstein--de Haas dynamics~\cite{Dornes2019}.

Magnetic nanoparticles provide a natural platform for these effects. Their coupled spin--rotational dynamics has been studied theoretically~\cite{Bretzel2009,Usov2015,Rusconi2016,Keshtgar2017,Sato2022}, while levitated optomechanics has enabled the rotation of nanoparticles at GHz frequencies~\cite{Reimann2018,Ahn2018,Jin2021,Zielinska2024} and the trapping of ferromagnetic particles~\cite{Vinante2020,Gieseler2020}. Related magnetomechanical phenomena are investigated in micro- and nanoelectromechanical systems, where mechanical resonances enable sensitive measurements of magnetically generated torques~\cite{Fast2024}. The back-action of the magnetization on the rotation is limited by the ratio of the spin to the mechanical angular momentum, which decreases rapidly with the particle size. For particles with dimensions of tens of nanometers rotating at GHz frequencies, even a complete magnetization reversal changes the rotation frequency by only about $10^{-4}$ of its value. The mechanical motion then acts as an independent drive of the magnetic subsystem; the back-action becomes appreciable only for much smaller particles or molecular magnets~\cite{AhrensVinante2026}. The additional nonlinear effects that a mutual coupling of the two subsystems would produce, such as gyromagnetic bifurcations of the rotation~\cite{Sato2022}, are therefore hard to reach. If we focus instead on the magnetic subsystem and its dynamics, the rotation raises a different question: how is the nonlinear magnetization dynamics observed from another, non-rotating reference frame?

Answering this question requires distinguishing two kinds of mechanisms that generate new frequencies. The first is the intrinsic nonlinearity of the magnetization dynamics. For a single magnetic mode it manifests itself through amplitude-dependent frequency shifts~\cite{GurevichMelkov1996}, strongly anharmonic precession, and magnetization switching~\cite{Bertotti2009}; in extended systems, through three- and four-magnon scattering~\cite{GurevichMelkov1996}, Suhl instabilities~\cite{Suhl1957}, and spin-wave frequency combs~\cite{Hula2022}, arising, e.g., from magnon--skyrmion scattering~\cite{Wang2021} or curvature-induced magnon interactions~\cite{CurvedComb2026}.

The second kind comprises mechanisms that generate new spectral components without any intrinsic magnetic nonlinearity. Periodic modulation of a magnetic system produces Floquet sidebands~\cite{Xu2020Floquet}, and such a modulation may itself be generated by nonlinear magnetization dynamics, as demonstrated for magnetic vortices~\cite{FloquetVortex}. Another mechanism is frequency conversion by motion. Its simplest manifestation is the rotational Doppler effect, which shifts the magnetic resonance frequency of a rotating sample seen by a non-rotating observer~\cite{Lendinez2010}, as observed in spinning nuclear magnetic resonance~\cite{Chudo2015}. More generally, the motion of a spatially nonuniform magnetic field generates new temporal frequencies, as shown for moving magnetic boundaries~\cite{Hou2026} and for superconducting antennas with moving vortices~\cite{Pokusinskyi2026}. In these cases the frequency conversion originates from the motion, not from the magnetic medium. Such motion-induced frequency conversion is nevertheless referred to as nonlinear: the time-dependent motion of a magnetic boundary has been described as a nonlinear spin-wave Doppler effect that generates higher harmonics and frequency combs~\cite{Hou2026}, and a superconducting antenna with nearly harmonically oscillating vortices acts as a nonlinear element that converts the spatial nonuniformity of its field into higher temporal harmonics, while the magnetic layer responds linearly~\cite{Pokusinskyi2026}. A similar distinction is established in nonlinear acoustics, where the convective nonlinearity, which results from the transformation between the Lagrangian and Eulerian descriptions of the medium, adds to the nonlinearity of the medium itself~\cite{HamiltonBlackstock1998}.In contrast to the translational motion considered in Refs.~\cite{Hou2026,Pokusinskyi2026}, the rotation acts here both as the source of the kinematic nonlinearity and, through the Barnett field, as a control parameter of the intrinsic one.

A rotating nanoparticle brings these two classes together, and it does so in a way that makes the choice of the reference frame physically decisive. For uniform rotation about a principal axis, the Barnett field is stationary in the body-fixed frame, where the problem is equivalent to a static anisotropic particle in a constant effective field: seen from the body, the rotation offers nothing more than a tunable bias. In the laboratory frame, however, the same magnetization dynamics is observed through a moving, spatially inhomogeneous stray field. The shape anisotropy carries the magnetization around with the body, and the field at a fixed observation point is modulated by the mechanical rotation. The answer to the question posed above is therefore not a simple frequency shift: the transformation between the frames itself mixes frequencies, so that an additional nonlinearity, absent in the body frame, appears in the laboratory.

In this work we demonstrate such a kinematic type of nonlinearity, nonlinear in the orientation of the particle rather than in its magnetization, which appears when a mechanically rotating magnet is observed from the laboratory frame: the intrinsic, nonlinear magnetization dynamics is modulated, in the laboratory frame, by the frequency of the mechanical motion. We consider a single-domain YIG ellipsoid rotating about its shortest principal axis and show that the rotation frequency acts as a control parameter of the internal dynamics. Through the Barnett field, it switches the magnetization between two regimes, precession about an equilibrium direction fixed to the particle and circulation around the rotation axis, separated by a separatrix near which the dynamics becomes strongly anharmonic. In the laboratory frame, the stray field combines this internal motion with the rotation and with the near-field harmonics of the rotating shape into a spectrum of combination frequencies. The $C_2$ symmetry of the ellipsoid imposes selection rules on this spectrum that differ qualitatively between the two regimes and allow the dynamical state of the particle to be identified directly from the measured signal.

\section{\label{sec:model}Model}

\begin{figure}[t]
\centering
\includegraphics[width=\columnwidth]{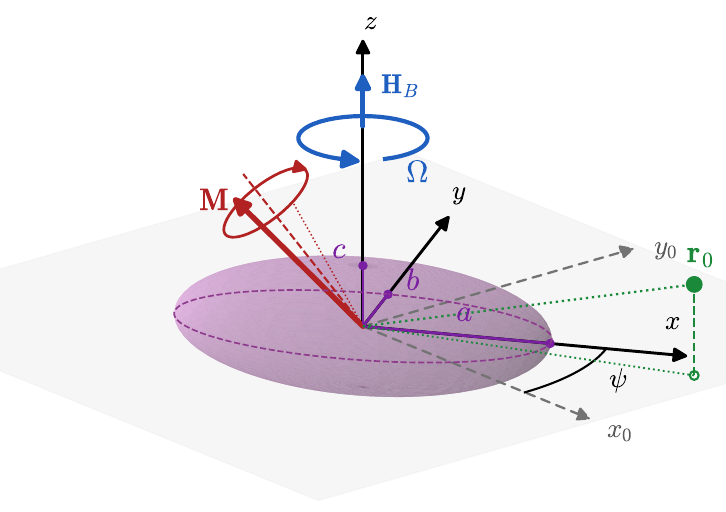}
\caption{Schematic of the system. A single-domain YIG ellipsoid with semiaxes $a>b>c$ rotates with the angular velocity $\Omega$ about its shortest axis $z$. In the body-fixed (rotating) reference frame the rotation acts on the magnetization as the Barnett field $\mathbf{H}_B=\boldsymbol{\Omega}/\gamma$. The body-fixed axes $x$ and $y$ (solid) are rotated by the angle $\psi=\Omega t$ with respect to the axes $x_0$ and $y_0$ of the laboratory reference frame (dashed). The magnetization $\mathbf{M}$ precesses about an equilibrium direction fixed to the body (red cone) or, at higher rotation frequencies, circulates around the $z$ axis. The stray field is evaluated at the observation point $\mathbf{r}_0$ (green), fixed in the laboratory reference frame; its projection onto the $x_0$--$y_0$ plane is marked by the open circle.} 
    \label{fig:1}
\end{figure}

\subsection{\label{sec:equations}Equations of motion}

Let us consider magnetization dynamics of a uniformly magnetized (monodomain) ellipsoid with semiaxes $a$, $b$, and $c$ along the axes $x$, $y$, and $z$ of the body-fixed (rotating) reference frame (Fig.~\ref{fig:1}). There are two well-known effects, which describe the coupling between rotation and magnetism. At first, according to the Barnett effect, a rotating ferromagnet magnetizes along its rotation axis~\cite{Barnett1915}. In the rotating reference frame, this can be described by an effective magnetic field (Barnett field), proportional to the angular velocity~\cite{Matsuo2011}. At the same time, there is an opposite effect called the Einstein--de Haas effect, which states that a change in magnetization causes the body to rotate due to conservation of angular momentum~\cite{EinsteinDeHaas1915}.

The magnetic dynamics of the system follows the Landau--Lifshitz equation:
\begin{equation}
\frac{d\mathbf{M}}{dt}
=
-\gamma \left[ \mathbf{M}\times
\left(
\mathbf{H}_0-\hat{\mathbf{N}}\mathbf{M}-\mathbf{H}_B
\right)\right],
\label{eq:LL}
\end{equation}
where $\gamma$ is the gyromagnetic ratio, $\mathbf{H}_0$ is the external magnetic field, which we set to zero in this work, and $\mathbf{H}_B=\boldsymbol{\Omega}/\gamma$ is the Barnett field caused by the mechanical rotation of the ellipsoid. Here $\mathbf{M}$ is the magnetization and $\hat{\mathbf{N}}$ is the demagnetizing tensor, which in the chosen coordinate system has a diagonal form. In the absence of magnetocrystalline anisotropy, the effective field arises purely from the shape anisotropy.

At the same time, in the general case, when the body rotates around three arbitrary axes, its mechanical dynamics in the body-fixed reference frame, associated with the principal axes of the ellipsoid, are described by Euler's equation:
\begin{equation}
\frac{d\mathbf{L}}{dt}+\boldsymbol{\Omega}\times\mathbf{L}=\mathbf{T},
\label{eq:euler}
\end{equation}
where $\mathbf{T}=V\,\mathbf{M}\times\hat{\mathbf{N}}\mathbf{M}$ and $\mathbf{L}=\hat{\mathbf{I}}\boldsymbol{\Omega}$ is the angular momentum of the body, $\boldsymbol{\Omega}$ is its angular velocity with respect to the laboratory reference frame, $\hat{\mathbf{I}}$ is the inertia tensor, and $V$ is the ellipsoid's volume. All vectors are expressed by their components along the principal axes of the ellipsoid. Term $\boldsymbol{\Omega}\times\mathbf{L}$ appears because these axes rotate together with the body. Here $\mathbf{T}$ is the magnetic torque acting on the body due to the effective field: the torque of the demagnetizing field acting on the magnetization is transferred to the body, since the total angular momentum, mechanical and spin, is conserved. Note that exactly this term, $\mathbf{T}$, is responsible for the Einstein--de Haas effect. 
 By solving system of equations (\ref{eq:LL}) and (\ref{eq:euler}), one can obtain the time evolution of the magnetization and the angular velocity components in the body-fixed reference frame.

\subsection{\label{sec:lab}Stray field in the laboratory reference frame}

Finally, let us find the magnetic field generated by the rotating ellipsoid outside itself. In the body-fixed reference frame, where the particle is at rest, it can be written as
\begin{equation}
\mathbf{H}(\mathbf{r},t)=-\hat{\mathbf{N}}_{\mathrm{ext}}(\mathbf{r})\,\mathbf{M}(t),
\label{eq:H_body}
\end{equation}
where $\hat{\mathbf{N}}_{\mathrm{ext}}(\mathbf{r})$ is the external demagnetizing tensor of the ellipsoid~\cite{Tejedor1995}. In contrast to the constant internal tensor $\hat{\mathbf{N}}$, $\hat{\mathbf{N}}_{\mathrm{ext}}(\mathbf{r})$ depends on the position and is in general not diagonal: the stray field is nonuniform, but it remains linear in the same uniform magnetization. Unlike the field of a uniformly magnetized sphere, it is not a pure dipole field; its higher multipoles reflect the shape of the body (Appendices~\ref{app:demag} and \ref{app:observation}).

However, to determine the magnetization and stray field in the laboratory reference frame, one has to also take into account the time-dependent orientation of the ellipsoid. This orientation is described by three angles, $\alpha$, $\beta$, and $\psi$, which define the rotation of the body-fixed reference frame relative to the laboratory reference frame through the rotation matrix
\begin{equation}
\hat{R}=\hat{R}_z(\psi)\,\hat{R}_y(\beta)\,\hat{R}_x(\alpha),
\label{eq:R_angles}
\end{equation}
which converts the components of a vector from the body-fixed to the laboratory reference frame. The angles $\alpha$, $\beta$, and $\psi$ are Tait--Bryan angles~\cite{Goldstein2002}; the sequence of rotations and the derivation of the following equations are given in Appendix~\ref{app:transformation}. The equations describing the time evolution of these angles have the following form:
\begin{equation}
\begin{aligned}
\dot{\alpha} &= \Omega_x + (\Omega_y \sin\alpha + \Omega_z \cos\alpha)\tan\beta, \\
\dot{\beta} &= \Omega_y \cos\alpha - \Omega_z \sin\alpha, \\
\dot{\psi} &= \frac{\Omega_y \sin\alpha + \Omega_z \cos\alpha}{\cos\beta}.
\end{aligned}
\label{eq:euler_angles}
\end{equation}
The sequence of rotations is chosen so that the rotation about the $z$ axis stays far from the singularity of the angle description. Then, the magnetization in the laboratory reference frame can be obtained using the rotation matrix:
\begin{equation}
\mathbf{M}_{\mathrm{lab}}(t) = \hat{R}(t)\,\mathbf{M}(t).
\label{eq:M_lab}
\end{equation}

For a fixed observation point $\mathbf{r}_0$ in the laboratory reference frame, its position in the body-fixed reference frame is $\hat{R}^{T}(t)\mathbf{r}_0$, which changes in time: seen from the particle, the observation point moves around it. The external demagnetizing tensor must therefore be evaluated at this position, and the resulting field must be transformed back to the laboratory reference frame. Thus, the stray magnetic field in the laboratory reference frame is
\begin{equation}
\mathbf{H}_{\mathrm{lab}}(\mathbf{r}_0,t) = -\hat{R}(t)\, \hat{\mathbf{N}}_{\mathrm{ext}}\big(\hat{R}^{T}(t)\mathbf{r}_0\big)\, \mathbf{M}(t).
\label{eq:H_lab}
\end{equation}
Both transformations are discussed in Appendix~\ref{app:transformation}.

\subsection{\label{sec:oneway}One-way coupling}

Equations~(\ref{eq:LL}) and (\ref{eq:euler}) couple the two subsystems in both directions, but the strengths of the two couplings are very different. The mechanical rotation acts on the magnetization through the Barnett field, which is proportional to $\Omega$ and is not weakened by the size of the particle. The magnetization acts on the rotation through the torque $\mathbf{T}$, and its effect on the angular velocity is limited by the ratio of the spin angular momentum to the mechanical one. The spin angular momentum of the particle, $S=VM_s/\gamma$, can at most be reversed, which changes the mechanical angular momentum $L=I\Omega$ by $2S$ and the angular velocity by
\begin{equation}
\frac{\Delta\Omega}{\Omega}\lesssim\frac{2S}{L}=\frac{2VM_s}{\gamma I\Omega}.
\label{eq:backaction}
\end{equation}
Since $V\propto l^3$ and $I\propto\rho\,l^5$, where $l$ is a typical semiaxis and $\rho$ the mass density, this ratio scales as $1/(\rho\,l^2\Omega)$. Correspondingly, for particles with dimensions of tens of nanometers rotating at GHz frequencies, the mechanical energy of the system
\begin{equation}
E_{\mathrm{mech}}=\frac12\,\boldsymbol{\Omega}\cdot\hat{\mathbf{I}}\boldsymbol{\Omega}
\label{eq:mechanical_energy}
\end{equation}
is several orders of magnitude larger than its magnetic energy
\begin{equation}
E_{\mathrm{mag}}=V\left(\frac12\,\mathbf{M}\cdot\hat{\mathbf{N}}\mathbf{M}+\mathbf{H}_B\cdot\mathbf{M}\right),
\label{eq:magnetic_energy}
\end{equation}
from which the effective field in Eq.~(\ref{eq:LL}) follows as $-V^{-1}\partial E_{\mathrm{mag}}/\partial\mathbf{M}=-\hat{\mathbf{N}}\mathbf{M}-\mathbf{H}_B$ (see Sec.~\ref{sec:parameters} for the estimates for the present particle).

In this case, the mechanical subsystem affects the magnetic dynamics, whereas the influence of the magnetic subsystem on the mechanical motion is negligibly small. Therefore, the magnetic torque $\mathbf{T}$ in Euler's equation can be neglected, and the coupled system of equations can be solved sequentially instead of self-consistently.

It is worth noting that a mutual coupling becomes appreciable only when $2S/L$ approaches unity, i.e., for particles of nanometer size or for molecular magnets~\cite{AhrensVinante2026}. In this case, the magnetic subsystem can noticeably affect the mechanical motion. However, thermal energy must also be taken into account, as it becomes comparable to the magnetic energy and can lead to fluctuations of the magnetic moment. This is an interesting problem; however, its investigation is beyond the objectives of this work.

\section{\label{sec:system}Model system and method}

\subsection{\label{sec:parameters}Particle and parameters}

We consider a YIG ellipsoid with semiaxes $a=60$~nm, $b=30$~nm, and $c=20$~nm, saturation magnetization  $M_s=139$~emu/cm$^3$, gyromagnetic ratio $\gamma/2\pi=2.8$~GHz/kOe, and mass density $\rho=5.17$~g/cm$^3$~\cite{Geller1957}. Its demagnetizing factors, $N_x/4\pi=0.137$, $N_y/4\pi=0.338$, and $N_z/4\pi=0.526$ (Appendix~\ref{app:demag}), define the anisotropy fields $(N_y-N_x)M_s=352$~Oe and $(N_z-N_x)M_s=682$~Oe; the frequency of the uniform precession of the particle at rest is $f_{\mathrm{FMR}}=\gamma M_s\sqrt{(N_y-N_x)(N_z-N_x)}/2\pi=1.37$~GHz~\cite{GurevichMelkov1996}. The energy barrier for the reversal of the magnetization through the intermediate axis, $\tfrac12(N_y-N_x)M_s^2V$, amounts to about $90\,k_BT$ at room temperature, so that the particle is thermally stable and its magnetization can be treated as a classical macrospin.

We consider rotation frequencies $f_{\mathrm{rot}}=\Omega/2\pi$ of up to about 2~GHz, the range reached with levitated nanoparticles~\cite{Reimann2018,Ahn2018}. The corresponding Barnett fields, $H_B=\Omega/\gamma$, reach $571$~Oe at $f_{\mathrm{rot}}=1.6$~GHz and are thus comparable with the anisotropy fields; the rotation is therefore able to change the magnetization dynamics qualitatively.

Here we neglect the Gilbert damping, so that the model describes the magnetization dynamics on time scales shorter than the relaxation time. For YIG the damping constant is of the order of $10^{-5}$, and even for $\alpha_G=10^{-4}$ the relaxation time at GHz frequencies, $1/(2\pi\alpha_G f)$, is of the order of $1~\mu$s, longer than the time series of a few hundred nanoseconds used to calculate the spectra; the resulting line broadening, $\sim 2\alpha_G f\lesssim0.3$~MHz, is below the frequency resolution. On longer time scales the magnetization relaxes to its equilibrium in the body-fixed frame, and only harmonics of $f_{\mathrm{rot}}$, both odd and even, remain (Supplementary Information, Sec.~S3.3).

\subsection{\label{sec:uniform}Uniform rotation}

We assume that the particle initially rotates about its shortest axis, $\boldsymbol{\Omega}(0)=(0,0,\Omega)$. This is the principal axis with the largest moment of inertia, about which the free rotation is stable. Since $\mathbf{L}=\hat{\mathbf{I}}\boldsymbol{\Omega}$ is then parallel to $\boldsymbol{\Omega}$, the term $\boldsymbol{\Omega}\times\mathbf{L}$ in Eq.~(\ref{eq:euler}) vanishes, and with $\mathbf{T}=0$ the angular velocity remains constant. Choosing the orientation at $t=0$ such that the body-fixed and laboratory axes coincide, Eqs.~(\ref{eq:euler_angles}) give $\alpha=\beta=0$ and $\dot{\psi}=\Omega$, i.e., $\psi=\Omega t$, and the rotation matrix~(\ref{eq:R_angles}) reduces to a rotation about the $z$ axis,
\begin{equation}
  \hat{R}(t)=\hat{R}_z(\Omega t),\qquad \Omega=2\pi f_{\mathrm{rot}}.
  \label{eq:R}
\end{equation}

In the body-fixed reference frame the rotation thus enters only through the constant Barnett field $\mathbf{H}_B=(0,0,\Omega/\gamma)$. The mechanical subsystem provides a static, not a dynamical, coupling to the magnetization: the problem is equivalent to a particle at rest in a constant axial field, whose magnitude is controlled by the rotation frequency.

The laboratory reference frame enters through the transformation~(\ref{eq:H_lab}). For the observation point $\mathbf{r}_0=(r_\perp\cos\varphi_0,\,r_\perp\sin\varphi_0,\,z_0)$, its position relative to the body,
\begin{equation}
  \boldsymbol{r}_0^{b}(t)=\hat{R}^T(t)\,\mathbf{r}_0=\big(r_\perp\cos(\varphi_0-\Omega t),\,r_\perp\sin(\varphi_0-\Omega t),\,z_0\big),
  \label{eq:rho0_circle}
\end{equation}
moves on a circle about the rotation axis. Since $\hat{R}$ leaves the $z$ components unchanged and multiplies the in-plane components by $e^{i\Omega t}$, Eq.~(\ref{eq:H_lab}) takes the form
\begin{equation}
\begin{aligned}
  H^{\mathrm{lab}}_z(t) &= H_z\big(\boldsymbol{r}_0^{\mathrm{b}}(t),t\big),\\
  H^{\mathrm{lab}}_x(t)+iH^{\mathrm{lab}}_y(t) &= e^{i\Omega t}\big[H_x\big(\boldsymbol{r}_0^{\mathrm{b}}(t),t\big)+iH_y\big(\boldsymbol{r}_0^{\mathrm{b}}(t),t\big)\big],
\end{aligned}
\label{eq:H_lab_reduced}
\end{equation}
where $\mathbf{H}(\boldsymbol{r}^{\mathrm{b}},t)=-\hat{\mathbf{N}}_{\mathrm{ext}}(\boldsymbol{r}^{\mathrm{b}})\mathbf{M}(t)$ is the stray field in the body-fixed reference frame, Eq.~(\ref{eq:H_body}).

\section{\label{sec:results}Magnetization dynamics and stray field}

\begin{figure*}[p]
    \centering
    \includegraphics[width=\textwidth]{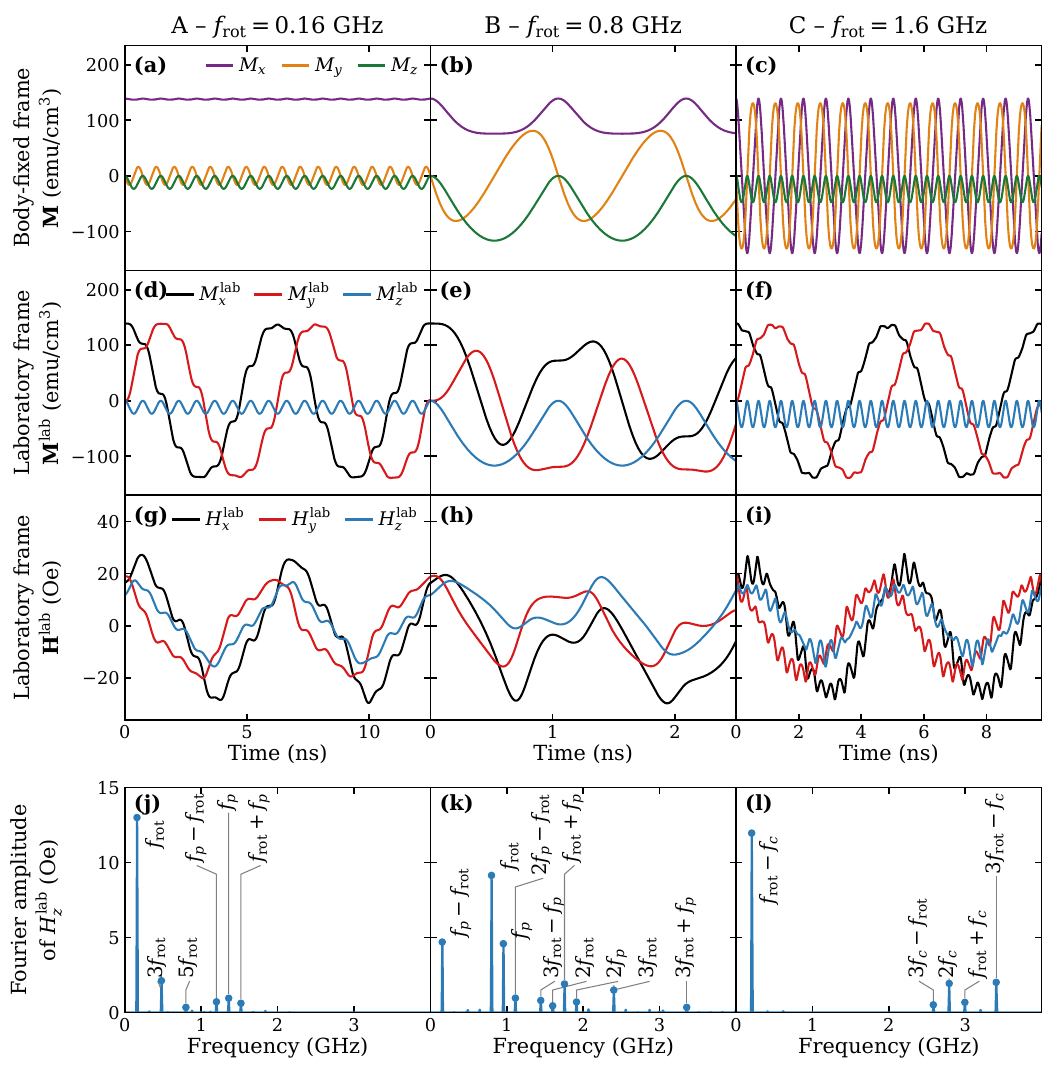}
    \caption{Magnetization dynamics of the ellipsoid rotating about the $z$-axis at frequencies
    $f_{\mathrm{rot}}=0.16$~GHz (left), $0.8$~GHz (middle), and $1.6$~GHz (right), marked A, B,
    and C in Fig.~\ref{fig:4}. From top to bottom: (a,b,c) magnetization components in the
    body-fixed reference frame, (d,e,f) magnetization in the laboratory reference frame, (g,h,i)
    stray field in the laboratory reference frame at a fixed observation point
    $\mathbf{r}_0=(100,50,30)$~nm, and (j,k,l) Fourier amplitude of the $z$-component of the stray
    field in the laboratory reference frame, $H_z^{\mathrm{lab}}$, calculated from a 400~ns time
    series and plotted on a common scale. The spectral lines are labeled by the combination
    frequencies $|nf_{\mathrm{rot}}+kf_p|$ (precession, $f_{\mathrm{rot}}=0.16$ and $0.8$~GHz) and
    $|nf_{\mathrm{rot}}+kf_c|$ (circulation, $f_{\mathrm{rot}}=1.6$~GHz), where $f_p$ and $f_c$ are
    the frequencies of the precession and circulation in the body-fixed reference frame; lines
    weaker than 2.5\% of the strongest line in a panel are not labeled. The components in the
    body-fixed and laboratory reference frames are shown in different colors. The time windows
    cover two rotation periods for $f_{\mathrm{rot}}=0.16$ and $0.8$~GHz and two periods of the
    dominant line, $f_{\mathrm{rot}}-f_c$, for $f_{\mathrm{rot}}=1.6$~GHz.}
    \label{fig:2}
\end{figure*}

The solutions of the Euler equation~(\ref{eq:euler}) and the Landau--Lifshitz equation~(\ref{eq:LL}) depend on the initial conditions. In all calculations we use $\mathbf{M}(0)=(M_s,0,0)$, the equilibrium of the particle at rest, which is no longer an equilibrium in the presence of the Barnett field. This state corresponds to a sudden spin-up: the particle, initially at rest with $\mathbf{M}$ along its long axis, is set into rotation within a time short compared with the precession period, $1/f_p\lesssim1$~ns. At $t=0$ only the Barnett field exerts a torque, and Eq.~(\ref{eq:LL}) gives $\dot\varphi(0)=-\Omega$, i.e., the magnetization is at rest in the laboratory frame. After a slow spin-up, $\mathbf{M}$ would instead follow its equilibrium adiabatically. The frequencies and amplitudes of the spectral lines, and the rotation frequency at which the separatrix is crossed, depend on this initial state, whereas the selection rules of Sec.~\ref{sec:selection}, which follow from symmetry, do not.

Figure~\ref{fig:2} shows the results for three rotation frequencies, $f_{\mathrm{rot}}=0.16$, $0.8$, and $1.6$~GHz.
In the body-fixed reference frame (first row), the three cases represent qualitatively different types of motion. At $f_{\mathrm{rot}}=0.16$~GHz [Fig.~\ref{fig:2}(a)], the magnetization precesses with a small amplitude about an equilibrium direction close to the long axis of the particle: $M_x$ remains almost constant, while $M_y$ and $M_z$ oscillate harmonically, shifted by a quarter of a period. At $f_{\mathrm{rot}}=0.8$~GHz [Fig.~\ref{fig:2}(b)], the precession has a much larger amplitude: $M_y$ and $M_z$ oscillate strongly, $M_x$ oscillates between about $0.55M_s$ and $M_s$, and the waveforms are visibly distorted from sinusoids, which indicates a nonlinear motion. At $f_{\mathrm{rot}}=1.6$~GHz [Fig.~\ref{fig:2}(c)], the dynamics changes qualitatively: $M_x$ and $M_y$ oscillate with an amplitude close to $M_s$ and are shifted by a quarter of a period, i.e., the magnetization circulates around the rotation axis, while $M_z$ oscillates at twice this frequency.

In the laboratory reference frame (second row), the in-plane magnetization additionally rotates with the particle, whereas $M_z$ is the same in both reference frames. At $f_{\mathrm{rot}}=0.16$~GHz [Fig.~\ref{fig:2}(d)], the in-plane magnetization follows the mechanical rotation, with small steps caused by the precession. At $f_{\mathrm{rot}}=1.6$~GHz [Fig.~\ref{fig:2}(f)], it rotates much more slowly than the particle, because the circulation in the body-fixed reference frame runs opposite to the mechanical rotation. The stray field  at the observation point $\mathbf{r}_0=(100,50,30)$~nm (third row) follows these motions and contains, in addition, faster components that come from the near field of the rotating particle.

Even at a first glance, the results demonstrate that the stray field in the laboratory reference frame exhibits pronounced nonlinear behavior, even when the magnetization dynamics in the body-fixed reference frame is nearly harmonic. More clear, the nature of this behavior differs dramatically for the three considered rotation frequencies. One particular  feature is that, at $f_{\mathrm{rot}}=0.16$~GHz, the dominant peak in the Fourier spectrum coincides with the rotation frequency (Fig.~\ref{fig:2}(j)), whereas at $f_{\mathrm{rot}}=1.6$~GHz, the dominant spectral peak is found at a frequency approximately eight times lower (Fig.~\ref{fig:2}(l)). At the same time, the intermediate case, $f_{\mathrm{rot}}=0.8$~GHz, is not less remarkable: it exhibits the strongest nonlinear character, accompanied by a rich and dense spectrum of peaks (Fig.~\ref{fig:2}(k)). At $f_{\mathrm{rot}}=0.16$~GHz [Fig.~\ref{fig:2}(j)], the dominant line at $f_{\mathrm{rot}}$ is accompanied by weaker lines at $3f_{\mathrm{rot}}$ and $5f_{\mathrm{rot}}$ (0.48 and 0.80~GHz) and a group of three lines at about 1.20, 1.36, and 1.52~GHz, i.e., at the precession frequency $f_p\approx1.36$~GHz and at $f_p\pm f_{\mathrm{rot}}$. At $f_{\mathrm{rot}}=1.6$~GHz [Fig.~\ref{fig:2}(l)], there is no line at $f_{\mathrm{rot}}$, and the dominant line at about 0.2~GHz is accompanied by a group of weaker lines between 2.6 and 3.4~GHz. At $f_{\mathrm{rot}}=0.8$~GHz [Fig.~\ref{fig:2}(k)], the line at $f_{\mathrm{rot}}$ is accompanied by strong lines at about 0.17 and 0.97~GHz and by many weaker lines extending up to about 3.4~GHz. These observations raise the question: what is the underlying nature of the observed nonlinear behavior?

\section{\label{sec:discussion}On the nature of the nonlinearity}

\subsection{\label{sec:regimes}Energy landscape and dynamical regimes}

\begin{figure*}[t]
    \centering
    \includegraphics[width=\textwidth]{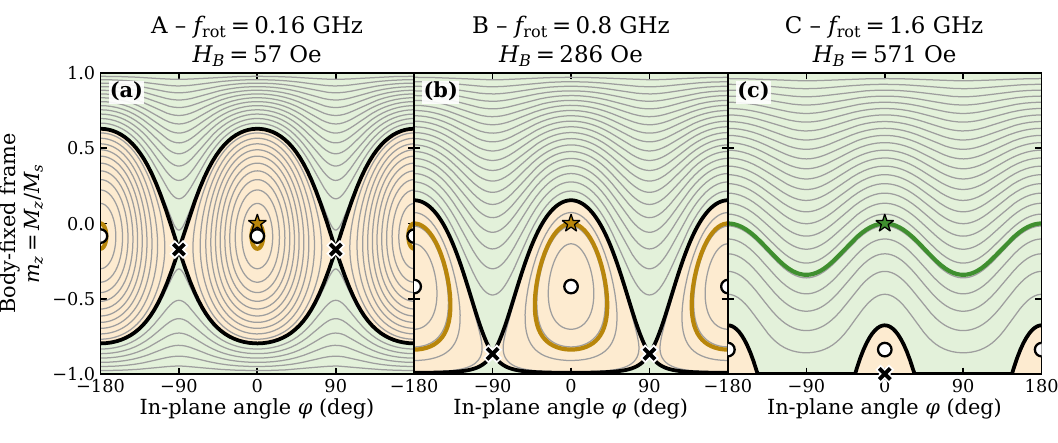}
    \caption{Phase portraits of the undamped magnetic dynamics of a rotating ellipsoid in the
    body-fixed reference frame for the rotation frequencies A, B, and C marked in
    Fig.~\ref{fig:4}. Thin gray lines are trajectories corresponding to different constant
    energies; the thick black line is the separatrix passing through the saddle points, which
    separates the precessional and circulation regimes of the motion. The regions of precession
    and circulation are shaded in light orange and light green, respectively. Open circles mark
    stable equilibrium states (energy minima), black crosses are unstable saddle points, and the
    star indicates the initial state, $\mathbf{M}(0)=(M_s,0,0)$, used in the calculations; the
    thick line is the trajectory starting from this state. The star and the trajectory are dark
    yellow in the precession regime and green in the circulation regime, as in Fig.~\ref{fig:4}.}
    \label{fig:3}
\end{figure*}

Let us first consider how the rotation of the ellipsoid affects the equilibrium orientation of its magnetization. In the absence of rotation, the magnetization aligns with the long axis of the ellipsoid due to shape anisotropy. In our coordinate system, this axis lies in the plane perpendicular to the rotation axis, $z$. When the particle rotates, the Barnett field acts on the magnetization in the same way as an external axial field. As a result, the equilibrium magnetization orientation is determined by the competition between the shape-anisotropy energy and the Zeeman-like energy in the Barnett field. Thus, the equilibrium angle $\theta_0$ between magnetization and $z$-axis can be found from the minimization of the magnetic energy (Eq.(\ref{eq:magnetic_energy})): 
\begin{equation}
\cos\theta_0 =
-\frac{H_B}{(N_z-N_x)M_s},
\label{eq:equilibrium_angle}
\end{equation}
 The higher the rotation frequency, the stronger Barnett field and the closer magnetization to the rotational axis. The minus sign means that the magnetization tilts towards $-z$, i.e., $M_z<0$ for $\boldsymbol{\Omega}$ along $+z$. Equation~(\ref{eq:equilibrium_angle}) holds for $H_B<(N_z-N_x)M_s$, i.e., $f_{\mathrm{rot}}\lesssim1.9$~GHz. For the three considered cases, $f_{\mathrm{rot}}=0.16$, $0.8$, and $1.6$ GHz, the magnetization is tilted out of the $xy$ plane by $90^\circ-\theta_0=$ $5^\circ$, $25^\circ$, and $57^\circ$, respectively.

To understand the origin of the observed differences in the magnetization dynamics, we now turn to the analysis of phase portraits, which are the most transparent in the coordinates $(\varphi,m)$, where $\varphi$
is the in-plane (azimuthal) angle of $\mathbf{M}$ in the body-fixed reference frame and
$m=\cos\theta=M_z/M_s$. These variables are canonically conjugate:
the LL equation (\ref{eq:LL}) in the spherical coordinate system takes the form of
Hamilton's equations:
\begin{equation}
\dot{\varphi} = -\frac{\gamma}{M_s}\frac{\partial \varepsilon}{\partial m},
\qquad
\dot{m} = \frac{\gamma}{M_s}\frac{\partial \varepsilon}{\partial \varphi},
\end{equation}
where $\varepsilon(\varphi,m)=E_{\mathrm{mag}}/V$ is the magnetic energy density given by Eq.~(\ref{eq:magnetic_energy}), expressed through the canonical coordinates $\varphi$ and $m$:
\begin{equation}
\begin{aligned}
\varepsilon(\varphi,m)
={}&\frac{M_s^2}{2}
\left[
(N_x\cos^2\varphi+N_y\sin^2\varphi)(1-m^2)
+N_zm^2
\right]\\
&+H_BM_sm.
\end{aligned}
\end{equation}
Since the magnetic energy is conserved the magnetization trajectory is determined by the condition $\varepsilon(\varphi,m)=\varepsilon_0$, where $\varepsilon_0$ is a constant energy density defined by the initial conditions.

By plotting the constant-energy contours in the $(\varphi,m)$ plane, one can obtain phase portraits (Fig.~\ref{fig:3}), which show possible magnetization trajectories.
Each portrait contains two minima, around which
closed orbits are formed, as well as saddle points connected by the separatrix. For $f_{\mathrm{rot}}\lesssim0.92$~GHz the saddle points lie in the $yz$ plane, at $\varphi=\pm90^\circ$; at higher frequencies they disappear, and a single saddle point remains at the pole $m=-1$ [Fig.~\ref{fig:3}(c)]. The separatrix separates closed precessional orbits from circulating trajectories, along which the magnetization rotates by $360^\circ$ in the body-fixed reference frame.

The initial state $\mathbf{M}(0)=(M_s,0,0)$ is marked by the star. At $f_{\mathrm{rot}}=0.16$~GHz (Fig.~\ref{fig:3}(a)), the Barnett field is relatively
small, and the equilibrium magnetization positions
( open circles) lie close to the long axis of the ellipsoid
(the $x$ axis). 
 One can infer that for our
initial conditions the magnetization performs small,
nearly harmonic oscillations, which is in agreement with the time dependence of the magnetization components shown in Fig.~\ref{fig:2}(a). The frequency of these oscillations, $f_p\approx1.36$~GHz [Fig.~\ref{fig:4}(a)], is close to ferromagnetic resonance (FMR) frequency of the particle at rest, $f_{\mathrm{FMR}}=1.37$~GHz, given by the Kittel formula (Sec.~\ref{sec:parameters}).

The intermediate case, $f_{\mathrm{rot}}=0.8$~GHz (Fig.~\ref{fig:3}(b)), is particularly
interesting. For our initial conditions, the magnetization
still moves along a closed precessional orbit, but this orbit
lies close to the separatrix. As a result, the motion becomes
strongly nonlinear, which is also reflected in the time
dependence of the magnetization components in Fig.~\ref{fig:2}(b) and rich Fourier spectra in Fig.~\ref{fig:2}(k).

A further increase of the rotation frequency shifts the equilibrium positions and the separatrix
towards the rotation axis, corresponding to $m=-1$
(Fig.~\ref{fig:3}(b,c)). This effect is most pronounced at
$f_{\mathrm{rot}}=1.6$~GHz, where the separatrix lies very close to the lower boundary of the phase space, and the region of closed
orbits around the minima becomes strongly compressed.
For our initial conditions, the magnetization is in the 
circulation regime, which now explains Fig.~\ref{fig:2}(c), where
the in-plane magnetization components oscillate with an
amplitude close to the saturation magnetization. However, note that these oscillations remain almost harmonic despite their
large amplitude. The axial component oscillates at $2f_c$, as required by the symmetry of the circulating orbit (Sec.~\ref{sec:selection}).

\subsection{\label{sec:frequency}Intrinsic nonlinearity}

\begin{figure*}[t]
    \centering
    \includegraphics[width=\textwidth]{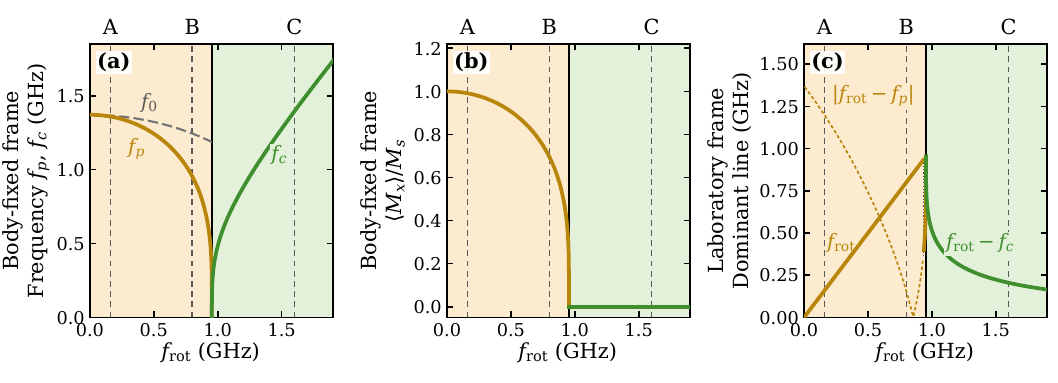}
    \caption{(a) Precession and circulation frequencies, $f_p$ and $f_c$, of the magnetization
    in the body-fixed reference frame; the dashed line is the frequency $f_0$ of small-amplitude precession about the equilibrium direction, $f_0=\gamma M_s\sqrt{(N_y-N_x)(N_z-N_x)(1-m_0^2)}/2\pi$ with $m_0=-H_B/[(N_z-N_x)M_s]$, which reduces to $f_{\mathrm{FMR}}$ at $f_{\mathrm{rot}}=0$. (b) The $x$ component of the
    magnetization, time-averaged over many periods. (c) Frequency of the dominant line (thick
    lines) in the Fourier spectrum of the $z$ component of the stray field in the laboratory
    reference frame; thin dotted lines show the subdominant line, $f_{\mathrm{rot}}$ or
    $|f_{\mathrm{rot}}-f_p|$, which takes over at $f_{\mathrm{rot}}\approx0.93$~GHz, where the
    amplitudes of both lines are equal. All quantities in (a--c) are plotted as functions of the
    particle rotation frequency. The precession and circulation regimes are shaded as in
    Fig.~\ref{fig:3}; the black vertical line marks the separatrix crossing at
    $f_{\mathrm{rot}}=0.954$~GHz, and the dashed lines A, B, and C indicate the rotation
    frequencies considered in Fig.~\ref{fig:2}.}
    \label{fig:4}
\end{figure*}

For a deeper understanding of how particle rotation
affects the magnetization dynamics, we have investigated
how several characteristics of the system, shown in
Fig.~\ref{fig:4}, change with the rotation frequency. Starting from $f_p\approx f_{\mathrm{FMR}}$ at low $f_{\mathrm{rot}}$ (see above), as  the rotation frequency increases,
the phase trajectory approaches the separatrix, leading
to a strong increase in the precession amplitude and a pronounced decrease in its frequency. The motion thus becomes significantly nonlinear and exhibits the
so-called mode softening (Fig.~\ref{fig:4}(a)). After crossing the separatrix (vertical solid line, $f_{\mathrm{rot}}\approx0.95$~GHz), the character of the motion changes qualitatively from precession to circulation around the rotation axis. A further increase in $f_{\mathrm{rot}}$
leads to an increase in the magnetization circulation frequency $f_c$ as well.

Figure~\ref{fig:4}(b) shows the normalized $x$ component of the magnetization
time-averaged over many periods. At low $f_{\mathrm{rot}}$, the magnetization is directed almost
along the long axis of the ellipsoid ($x$-axis), and its average $x$ component is therefore close
to 1. As the rotation frequency increases, the
Barnett field tilts the magnetization equilibrium direction towards the $z$ axis, reducing its $x$ projection. As the separatrix is approached, it decreases continuously to zero, and it remains zero in the circulation regime, since the magnetization begins to complete full
rotations around the rotation axis. 

Since the nonlinearity of a trajectory is determined by its position
relative to the separatrix, a convenient measure of its degree of the nonlinearity is parameter $\kappa$: 
\begin{equation}
    \kappa = \frac{\varepsilon - \varepsilon_{min}}{\varepsilon_{sep} - \varepsilon_{min}},
    \label{eq:kappa}
\end{equation}
where $\varepsilon_{min}$ and $\varepsilon_{sep}$ are the energies of
the minimum and of the separatrix. $\kappa \to 0$ for small linear
oscillations, $0 < \kappa < 1$ in the precessional regime, $\kappa > 1$ in the
circulation regime and $\kappa = 1$ on the separatrix exhibiting maximal nonlinearity. For considered cases,
we obtain $\kappa = 0.014$, $0.535$, and $26.9$ for
$f_{\mathrm{rot}} = 0.16$, $0.8$, and $1.6$~GHz, respectively. However, while $\kappa$ provides an indication of nonlinearity in the precessional regime, it is not an obvious measure of anharmonicity in the circulation regime, where a large $\kappa$ does not necessarily mean strongly nonlinear dynamics. To quantify the anharmonicity in both regimes, we use the total harmonic distortion

\begin{equation}
\mathrm{THD} =
\frac{1}{|c_{k_1}|}\sqrt{\sum_{k\neq0,\,k_1}|c_k|^2},
\label{eq:THD}
\end{equation}
where $c_k$ are the Fourier amplitudes of the magnetization signal in the body-fixed reference frame, at the frequencies $kf$ with $f=f_p$ or $f_c$, and $k_1$ is the index of the fundamental. The THD is calculated from $M_y(t)$ in the precessional regime and from $M_x(t)+iM_y(t)$ in the circulation regime.  In the precession about the $x$ axis, $M_y$ oscillates at $f_p$, whereas $M_x$ oscillates mainly at $2f_p$; since $M_y$ is real, we take $k_1=1$ and sum over $k>1$. In the circulation, $M_x+iM_y$ rotates opposite to $\boldsymbol{\Omega}$, so that its fundamental lies at $-f_c$, $k_1=-1$, and the remaining harmonics measure the nonuniformity of the circulation. THD is $0.4\%$, $15\%$, and $5\%$ for $f_{\mathrm{rot}}=0.16$, $0.8$, and $1.6$~GHz, respectively.

\subsection{\label{sec:kinematic}Kinematic nonlinearity}

The analysis above concerns the magnetization dynamics in the body-fixed reference frame, where the only nonlinearity is the intrinsic one: the anharmonicity of the motion close to the separatrix, which generates the harmonics $kf$ of the precession or circulation frequency $f$. It explains why the case $f_{\mathrm{rot}}=0.8$~GHz is the most anharmonic, but it does not explain the spectra of the stray field in Figs.~\ref{fig:2}(j)--(l).
Importantly, the transformation to the laboratory reference frame not only changes
the frequencies of the magnetization dynamics in comparison with the body-fixed reference frame, but also introduces an additional source of nonlinearity
associated with the rotation of the particle as a whole.
We name this contribution as kinematic nonlinearity.

Its origin is seen in Eq.~(\ref{eq:H_lab_reduced}). The field measured in the laboratory reference frame combines two time-dependent factors: the magnetization $\mathbf{M}(t)$, which oscillates at the internal frequency $f$, and the rotation, which enters through the factor $e^{i\Omega t}$ and through the motion of the observation point relative to the body. The field is linear in the magnetization, but the coefficients of this linear relation depend periodically on time. For a prescribed rotation, the relation between $\mathbf{M}$ and $\mathbf{H}^{\mathrm{lab}}$ is thus linear with time-periodic coefficients. The nonlinearity concerns the orientation of the particle: the field depends on the rotation angle through the rotation matrix and through the demagnetizing tensor at the moving observation point, both nonlinear functions of this angle, and it contains products of these factors with $\mathbf{M}$. Even a frozen magnetization therefore produces harmonics of $f_{\mathrm{rot}}$ (Fig.~\ref{fig:5}). This is the counterpart of the convective nonlinearity in acoustics and of the geometric nonlinearity of large rotations in mechanics, which is why we call it kinematic; in the spectrum it appears as kinematic frequency mixing. Such a product acts as a frequency mixer: every component $kf$ of the internal motion appears in the laboratory reference frame shifted by multiples of $f_{\mathrm{rot}}$, at the combination frequencies $|nf_{\mathrm{rot}}+kf|$. These frequencies are not generated by the magnetic medium, which may even move harmonically, but by the change of the reference frame.

The case $f_{\mathrm{rot}}=0.16$~GHz shows this most clearly. In the body-fixed reference frame the precession is almost linear ($\kappa=0.014$, THD${}=0.4\%$) and contains essentially a single frequency, $f_p\approx1.36$~GHz. Yet, of the six lines in the spectrum of $H_z$ [Fig.~\ref{fig:2}(j)], only the line at $f_p$ is present in the body-fixed reference frame.
 The line $f_{\mathrm{rot}}$ and its odd harmonics come from the rotation of the particle together with its magnetization and from the near field of the rotating shape, and the lines $f_p\pm f_{\mathrm{rot}}$ from the mixing of the precession with the rotation, i.e., the rotational Doppler effect. 

At $f_{\mathrm{rot}}=1.6$~GHz the circulation is also nearly harmonic (THD${}=5\%$), with $f_c\approx1.39$~GHz. Nevertheless, the dominant line of the stray field appears at $f_{\mathrm{rot}}-f_c\approx0.2$~GHz [Fig.~\ref{fig:2}(l)], a frequency that is present in neither subsystem separately. It corresponds to the slow rotation of the in-plane magnetization in the laboratory reference frame [Fig.~\ref{fig:2}(f)], which results from the circulation running opposite to the mechanical rotation. At $f_{\mathrm{rot}}=0.8$~GHz both nonlinearities act together: each harmonic $kf_p$ of the strongly anharmonic precession is mixed with the harmonics of $f_{\mathrm{rot}}$, which gives the densest spectrum [Fig.~\ref{fig:2}(k)].

To summarize, the kinematic nonlinearity also provides a direct signature of the dynamical regime. As shown in Fig.~\ref{fig:4}(c), in the
precessional regime the dominant spectral component
of the stray field coincides with particle rotation frequency $f_{\mathrm{rot}}$, whereas in the circulation regime it is equal to the difference of the frequencies $f_{\mathrm{rot}}-f_c$. At the separatrix the frequency of the dominant line is continuous: since $f_p,f_c\to0$, both $f_{\mathrm{rot}}-f_p$ and $f_{\mathrm{rot}}-f_c$ tend to $f_{\mathrm{rot}}$. What changes is the identity of the line and the disappearance of the line at $f_{\mathrm{rot}}$. The jump in Fig.~\ref{fig:4}(c) occurs slightly below the separatrix, at $f_{\mathrm{rot}}\approx0.93$~GHz, where the amplitudes of the lines at $f_{\mathrm{rot}}$ and $|f_{\mathrm{rot}}-f_p|$ are equal. Which combination lines are allowed in each regime, and why the line at $f_{\mathrm{rot}}$ disappears in the circulation regime, follows from the symmetry of the problem and is discussed in Sec.~\ref{sec:selection}.

\section{\label{sec:selection}Selection rules for the combination spectrum}

To establish the selection rules for the allowed frequencies in the stray-field spectrum, one needs to take into account the symmetries of both subsystems: the magnetization dynamics relative to the body-fixed ellipsoid and the rotation of the ellipsoid as a whole. We first consider the latter, assuming that the magnetization is frozen with respect to the ellipsoid. Since $\mathbf M_{\mathrm{lab}}=\hat R\mathbf M$, Eq.~(\ref{eq:H_lab}) can be rewritten as
\begin{equation}
\mathbf H_{\mathrm{lab}}(t)
=-\hat{\mathbf N}_{\mathrm{ext}}^{\mathrm{lab}}(t)\,
\mathbf M_{\mathrm{lab}}(t),
\label{eq:Nlab}
\end{equation}
with $\hat{\mathbf N}_{\mathrm{ext}}^{\mathrm{lab}}(t)
=
\hat R(t)\,
\hat{\mathbf N}_{\mathrm{ext}}\big(\hat R^{T}(t)\mathbf r_0\big)\,
\hat R^{T}(t)$, the external demagnetizing tensor expressed in the laboratory reference frame (Appendix~\ref{app:transformation}). The field is thus linear in $\mathbf M_{\mathrm{lab}}$, but with time-dependent coefficients (Sec.~\ref{sec:kinematic}).

When the ellipsoid rotates by an angle $\pi$ about the $z$ axis, corresponding to half of its rotation period $T_{\mathrm{rot}}=1/f_{\mathrm{rot}}$, the in-plane component of the magnetization in the laboratory reference frame changes sign, $\mathbf M_\parallel^{\mathrm{lab}}(t+T_{\mathrm{rot}}/2)=-\mathbf M_\parallel^{\mathrm{lab}}(t)$, whereas the axial component remains unchanged, $M_z^{\mathrm{lab}}(t+T_{\mathrm{rot}}/2)=M_z^{\mathrm{lab}}(t)$. Thus, the in-plane magnetization contains only odd harmonics of $f_{\mathrm{rot}}$, while the axial component contains only even ones. In fact, since $\mathbf M_{\mathrm{lab}}$ is obtained by rotating a constant vector, its in-plane component contains only the harmonics $\pm f_{\mathrm{rot}}$, and its axial component is static.

At the same time, the ellipsoid is invariant under a rotation by $\pi$ about the $z$ axis and, therefore, the external demagnetizing tensor $\hat{\mathbf N}_{\mathrm{ext}}^{\mathrm{lab}}$ has the same value after half of the period: $\hat{\mathbf N}_{\mathrm{ext}}^{\mathrm{lab}}(t+T_{\mathrm{rot}}/2)=\hat{\mathbf N}_{\mathrm{ext}}^{\mathrm{lab}}(t)$. Consequently, it contains only even harmonics of $f_{\mathrm{rot}}$. Therefore,  multiplication by this tensor preserves the parity of the magnetization harmonics: the contribution of $\mathbf M_\parallel$ to the stray field contains only odd harmonics of $f_{\mathrm{rot}}$, whereas the contribution of $M_z$ contains only even harmonics. The higher harmonics, $3f_{\mathrm{rot}}$, $5f_{\mathrm{rot}}$, and so on, come from the time dependence of $\hat{\mathbf N}_{\mathrm{ext}}^{\mathrm{lab}}$, i.e., from the near field of the rotating shape (Appendix~\ref{app:observation}).

Now let us include the internal magnetization dynamics on top of that. The magnetization oscillates in the body-fixed reference frame with frequency $f$, where $f=f_p$ for precession and $f=f_c$ for circulation. Its Fourier harmonics, which arise from the anharmonic internal motion, are indexed by an integer number $k$, and the resulting stray-field spectrum consists of the linear combinations of the frequencies
\begin{equation}
f_{nk}=|nf_{\mathrm{rot}}+kf|,
\label{eq:combination}
\end{equation}
where $n$ is odd for the contribution of $\mathbf M_\parallel$ and even for that of $M_z$. Negative $k$ correspond to difference frequencies, such as $f_{\mathrm{rot}}-f_p$.
The allowed values of $k$ are determined by the symmetry of the magnetization trajectory, which is different for the precessional and circulation regimes.

In the precessional regime, the magnetization oscillates around one of the energy minima fixed to the body. No symmetry in this case imposes a parity restriction on $k$: the $C_2$ rotation maps an orbit around one minimum onto an orbit around the other minimum, so it does not relate the motion to itself. Therefore all integer harmonics are allowed in both $\mathbf M_\parallel$ and $M_z$, although for nearly linear precession the spectrum is dominated by $k=0,\pm1$. In the circulation regime, the magnetization orbit encircles the $z$ axis, fulfilling the conditions $\mathbf M_\parallel(t+T_c/2)=-\mathbf M_\parallel(t)$ and $M_z(t+T_c/2)=M_z(t)$, where $T_c=1/f_c$. Thus, only odd harmonics of $f_c$ are allowed in $\mathbf M_\parallel$, which therefore has zero time average, and only even harmonics in $M_z$.

Combining the selection rules for the mechanical rotation and the internal magnetization dynamics (taking into account contributions from both $\mathbf M_\parallel$ and $M_z$), one can formulate the following conditions for the allowed frequencies. In the precessional regime, $k$ is unrestricted, and only the parity of $n$ depends on the magnetization component: odd $n$ come from $\mathbf M_\parallel$ and even $n$ from $M_z$. In the circulation regime, both $n$ and $k$ are odd for $\mathbf M_\parallel$, and both are even for $M_z$; in either case $n+k$ is even. Altogether:
\begin{equation}
\begin{aligned}
\text{Precession:}\quad
&n,k\in\mathbb Z,\\
\text{Circulation:}\quad
&n+k=2l,\qquad l\in\mathbb Z.
\end{aligned}
\label{eq:selection}
\end{equation}
The spectra in Fig.~\ref{fig:2} agree with these rules; in particular, the line at $f_{\mathrm{rot}}$ ($n=1$, $k=0$) is absent in the circulation regime, where the dominant line is $|f_{\mathrm{rot}}-f_c|$ ($n=1$, $k=-1$).

The selection rules hold at every observation point, but the richness of the spectrum depends on its position (Appendix~\ref{app:observation}): the near-field harmonics of $f_{\mathrm{rot}}$ decay rapidly with distance.
On the axis, only the near-field harmonics vanish; the lines $f_{\mathrm{rot}}\pm kf$ remain.
In the equatorial plane the axial field component carries only the contribution of $M_z$.

\section{\label{sec:phase}Phase-modulation picture}

As it was shown above, the rotation of the particle modifies the frequency spectrum of the stray field generated by the magnetization dynamics. The same effect can also be viewed from the opposite perspective: the field produced by the rotating particle with frozen magnetization, which oscillates at $f_{\mathrm{rot}}$, is modified by the magnetization dynamics. As a result, the magnetization dynamics acts as a phase modulator of this rotational carrier: it changes the phase of the field and generates additional spectral components.

In the precessional regime, the magnetization dynamics modulates the phase of the carrier rather than its amplitude. For small precession amplitudes, the in-plane angle of the magnetization in the body-fixed reference frame oscillates as $\varphi(t)\approx\eta\sin(2\pi f_p t)$, where $\eta\approx M_{y,\max}/M_x$, while the magnitude of the in-plane magnetization remains practically constant. In the laboratory reference frame, the in-plane magnetization is obtained by rotating the magnetization through the angle $\Omega t$:
\begin{equation}
\begin{aligned}
&M_x^{\mathrm{lab}}+iM_y^{\mathrm{lab}}\approx M_\parallel\, e^{i\Phi(t)},\\
&\Phi(t)=2\pi f_{\mathrm{rot}}t+\eta\sin(2\pi f_p t),
\end{aligned}
\label{eq:PM}
\end{equation}
where $M_\parallel\approx M_s$ is the magnitude of the in-plane magnetization. Thus, the precession modulates the phase of the rotational carrier, with $\eta$ playing the role of the modulation index. In Eq.~(\ref{eq:PM}) the two motions enter the phase additively. Unlike in usual signal processing, where a slow modulation stretches and compresses the period of a fast carrier, here the modulation is faster than the carrier, $f_p\gg f_{\mathrm{rot}}$. The relation $\eta f_p\approx f_{\mathrm{rot}}$ is not a coincidence. In the harmonic approximation the angular velocity $\dot\varphi=2\pi\eta f_p\cos(2\pi f_pt)$ reaches its largest magnitude, $2\pi\eta f_p$, when the magnetization passes through $\varphi=0$, i.e., through its initial state. There $|\dot\varphi|=\Omega$, since the magnetization starts at rest in the laboratory frame (Sec.~\ref{sec:results}), and hence $\eta f_p=f_{\mathrm{rot}}$. The magnetization returns to this state once per precession period, and the instantaneous frequency of the in-plane magnetization in the laboratory frame then drops to zero: the magnetization stops and then catches up, which produces the steps in Fig.~\ref{fig:2}(d). The phase deviation is shown explicitly, and compared with that of a frozen magnetization, in Supplementary Information, Sec.~S4.
 Using the Jacobi--Anger expansion,
\begin{equation}
e^{i\Phi(t)}
=
\sum_{k=-\infty}^{\infty}
J_k(\eta)\,e^{i2\pi(f_{\mathrm{rot}}+kf_p)t},
\label{eq:JacobiAnger}
\end{equation}
we obtain a carrier with amplitude $J_0(\eta)$ and first sidebands at $f_{\mathrm{rot}}\pm f_p$, with amplitudes $J_{\pm1}(\eta)$. For $\eta\ll1$, their amplitude relative to the carrier is $|J_{\pm1}/J_0|\approx\eta/2$. These sidebands are the lines $n=1$, $k=\pm1$ of Eq.~(\ref{eq:combination}), i.e., the rotational Doppler shift of the precession frequency.

For the considered case $f_{\mathrm{rot}}=0.16$~GHz, $\eta\approx M_{y,\max}/M_x\approx0.12$~rad. This agrees well with the observed sideband amplitudes, which are approximately 6\% of the carrier amplitude for the peaks at $f_p\pm f_{\mathrm{rot}}\approx1.20$ and $1.52$~GHz, indicating that the phase modulation is shallow.


\section{\label{sec:level1} Summary}
We have theoretically investigated the magnetization dynamics and stray-field frequency spectrum of a rotating single-domain magnetic nanoparticle.
The two qualitatively distinct regimes of magnetization motion
in the body-fixed reference frame were observed: precession around an equilibrium
direction and circulation around the rotation axis. Their occurrence
is determined by the position of the magnetization trajectory
relative to the separatrix in the phase space. As the rotation
frequency increases, the Barnett field shifts the phase portrait
and drives the system from precession to circulation at $f_{\mathrm{rot}}\approx0.95$~GHz for the considered particle. In the
vicinity of the separatrix, the precessional motion becomes
strongly anharmonic.

We have further shown that transforming the magnetization
dynamics into the laboratory reference frame introduces an additional,
kinematic source of nonlinearity. The time-dependent rotation
mixes the frequencies of the internal magnetization dynamics
with the mechanical rotation frequency. As a result, the stray
field exhibits a rich spectrum of combination frequencies,
even when the magnetization dynamics in the body-fixed reference frame
is nearly harmonic. The allowed frequency components are
governed by selection rules that differ between the
precessional and circulation regimes: the dominant line appears at $f_{\mathrm{rot}}$ in the precessional regime and at $f_{\mathrm{rot}}-f_c$ in the circulation regime, in which the line at $f_{\mathrm{rot}}$ is forbidden. The lowest-order sidebands, $f_{\mathrm{rot}}\pm f_p$, correspond to the rotational Doppler shift of the precession and can be described as a phase modulation of the rotational carrier. While the selection rules hold at every observation point, the richness of the spectrum does not: the near-field harmonics of $f_{\mathrm{rot}}$ appear close to the particle and away from the rotation axis, whereas in the far field only the lowest combination lines survive. The presented findings establish mechanical rotation as a mechanism for controlling the frequency content of the magnetic stray fields and suggest its use as a phase modulator.

\begin{acknowledgments}
J.B. acknowledges support from the Deutsche Forschungsgemeinschaft (DFG) through projects 465098690 and 429194455. J.W.K. and J.K. acknowledge support from the National Science Centre, Poland (NCN), projects No.~UMO-2023/49/B/ST3/02920 and No.~UMO-2021/43/I/ST3/00550. J.W.K. also acknowledges support from the NCN, project No.~UMO-2020/39/I/ST3/02413.
\end{acknowledgments}

\section*{Author contributions}
J.W.K. conceived the idea of the study. J.K. developed the theoretical model, performed the calculations, and wrote the first draft of the manuscript. K.B. performed the micromagnetic simulations. J.B. contributed to the refinement of the theoretical model and to shaping the manuscript, including its structure, the framing of the significance of the work, and the emphasis on its main result. J.W.K. contributed to the development of the theory and to the interpretation of the results. J.B. and J.W.K. revised the manuscript. All authors participated in the discussion of the results and approved the final version of the manuscript.

\appendix
\section{\label{app:demag}Demagnetizing tensors of a uniformly magnetized ellipsoid}

For a uniform magnetization the only sources of the field are the surface charges $\sigma=\mathbf{M}\cdot\hat{\mathbf{n}}$, and the scalar potential is $\Phi=-\mathbf{M}\cdot\nabla\Psi$, with
\begin{equation}
  \Psi(\mathbf{r})=\int_V\frac{d^3r'}{|\mathbf{r}-\mathbf{r}'|}.
  \label{eq:Psi_def}
\end{equation}
The field at any point is therefore linear in $\mathbf{M}$,
\begin{equation}
  \mathbf{H}(\mathbf{r})=-\hat{\mathbf{N}}(\mathbf{r})\,\mathbf{M},\qquad \hat{\mathbf{N}}(\mathbf{r})=-\nabla\otimes\nabla\,\Psi(\mathbf{r}),
  \label{eq:Next_Psi}
\end{equation}
for a body of any shape, inside or outside it. Here $\otimes$ denotes the dyadic (outer) product of two vectors, which forms a second-rank tensor with components $(\mathbf{u}\otimes\mathbf{v})_{ij}=u_iv_j$. The tensor is a different symmetric $3\times3$ matrix, with trace $4\pi$ inside the body and zero outside. For the ellipsoid with semiaxes $l_i=a,b,c$ along $x_i=x,y,z$~\cite{Osborn1945},
\begin{equation}
  \Psi(\mathbf{r})=\pi abc\int_{\lambda}^{\infty}\Big(1-\sum_i\frac{x_i^2}{l_i^2+s}\Big)\frac{ds}{D(s)},
  \label{eq:Psi_ellipsoid}
\end{equation}
where $D(s)=[(a^2+s)(b^2+s)(c^2+s)]^{1/2}$, $\lambda=0$ inside the ellipsoid, and outside it $\lambda(\mathbf{r})$ is the largest root of $\sum_i x_i^2/(l_i^2+\lambda)=1$, i.e., the parameter of the confocal ellipsoid through $\mathbf{r}$. Inside, $\Psi$ is a quadratic polynomial, and Eq.~(\ref{eq:Next_Psi}) gives the constant tensor $\hat{\mathbf{N}}=\mathrm{diag}(N_x,N_y,N_z)$,
\begin{equation}
N_i = 2\pi abc \int_0^\infty\frac{ds}{(l_i^2+s)\,D(s)},
\qquad N_x+N_y+N_z=4\pi ,
\label{eq:demag_factors}
\end{equation}
so that the internal field is uniform. Outside, the dependence of $\lambda$ on position gives~\cite{Tejedor1995}
\begin{equation}
\hat{\mathbf{N}}_{\mathrm{ext}}(\mathbf{r})
=2\pi abc\left[\hat{A}(\lambda)-\frac{2\,\mathbf{g}\otimes\mathbf{g}}{D(\lambda)\,|\mathbf{g}|^2}\right],
\label{eq:N_ext}
\end{equation}
where $g_i=x_i/(l_i^2+\lambda)$ is normal to the confocal ellipsoid, and $\hat{A}=\mathrm{diag}(A_x,A_y,A_z)$ with $A_i(\lambda)=\int_\lambda^\infty ds/[(l_i^2+s)D(s)]$. The external tensor is symmetric and traceless; on the surface it satisfies $\hat{\mathbf{N}}_{\mathrm{ext}}=\hat{\mathbf{N}}-4\pi\hat{\mathbf{n}}\otimes\hat{\mathbf{n}}$, which expresses the boundary conditions for $\mathbf{B}$ and $\mathbf{H}$, and far from the particle it reduces to the dipole kernel (Appendix~\ref{app:observation}). 

For the ellipsoid the internal field and the Barnett field are both uniform, so that a uniform state rotating as a whole is an exact solution of the Landau--Lifshitz equation~\cite{Brown1963,Aharoni2000}, with the energy~(\ref{eq:magnetic_energy}), as in the Stoner--Wohlfarth model~\cite{StonerWohlfarth1948}. The semiaxes of the present particle are a few exchange lengths of YIG ($l_{\mathrm{ex}}=\sqrt{A/2\pi M_s^2}\approx17$~nm for $A\approx3.7\times10^{-7}$~erg/cm), so nonuniform deformations are suppressed by exchange; the nonuniform modes lie at higher frequencies and are not excited by the slow rotation. Micromagnetic simulations confirm that the uniform state of the 6:3:2 ellipsoid is stable up to semiaxes about five times larger than those of the present particle (Supplementary Information, Sec.~S2).

\section{\label{app:transformation}Transformation to the laboratory reference frame}

\emph{Rotation matrix.} The matrix $\hat{R}=\hat{R}_z(\psi)\hat{R}_y(\beta)\hat{R}_x(\alpha)$ of Eq.~(\ref{eq:R_angles}) converts the components of a vector from the body-fixed to the laboratory reference frame, $\mathbf{v}_{\mathrm{lab}}=\hat{R}\mathbf{v}$; a point with laboratory coordinates $\mathbf{r}$ has body-frame coordinates $\hat{R}^T\mathbf{r}$. The body-fixed axes are obtained from the laboratory axes by a rotation by $\psi$ about $z$, then by $\beta$ about the new $y$ axis, and finally by $\alpha$ about the resulting $x$ axis; equivalently, the same matrix describes rotations about the fixed laboratory axes in the reverse order, $\alpha$ about $x$, $\beta$ about $y$, and $\psi$ about $z$.

\emph{Kinematic equations.} Each angle contributes a rotation about its own axis at the given instant: $\dot{\psi}$ about $\hat{\mathbf{z}}$, $\dot{\beta}$ about $\hat{R}_z\hat{\mathbf{y}}$, and $\dot{\alpha}$ about the body axis $\hat{R}_z\hat{R}_y\hat{\mathbf{x}}$. Transforming $\boldsymbol{\omega}_{\mathrm{lab}}=\dot{\psi}\hat{\mathbf{z}}+\dot{\beta}\hat{R}_z\hat{\mathbf{y}}+\dot{\alpha}\hat{R}_z\hat{R}_y\hat{\mathbf{x}}$ to the body-fixed reference frame, $\boldsymbol{\Omega}=\hat{R}^T\boldsymbol{\omega}_{\mathrm{lab}}$, gives
\begin{equation}
\begin{aligned}
  \Omega_x &= \dot{\alpha}-\dot{\psi}\sin\beta,\\
  \Omega_y &= \dot{\beta}\cos\alpha+\dot{\psi}\sin\alpha\cos\beta,\\
  \Omega_z &= -\dot{\beta}\sin\alpha+\dot{\psi}\cos\alpha\cos\beta,
\end{aligned}
\label{eq:Omega_angles}
\end{equation}
and the combinations $\Omega_y\sin\alpha+\Omega_z\cos\alpha=\dot{\psi}\cos\beta$ and $\Omega_y\cos\alpha-\Omega_z\sin\alpha=\dot{\beta}$ yield Eqs.~(\ref{eq:euler_angles}). These become singular for $\beta=\pm\pi/2$, where the rotations by $\alpha$ and $\psi$ occur about the same axis and their rates diverge as $1/\cos\beta$; this is a singularity of the coordinates, not of the motion, like the longitude at the poles. For the rotation about $z$, $\beta\approx0$ is far from it, whereas for classical Euler angles (first and third rotation about $z$) the rotation about $z$ would lie exactly at the singularity. For $\boldsymbol{\Omega}=(0,0,\Omega)$ and $\alpha=\beta=0$ one obtains $\psi=\Omega t$ and Eq.~(\ref{eq:R}).

\emph{Stray field.} In the body-fixed reference frame the field is given by Eq.~(\ref{eq:H_body}). To find the field at the point $\mathbf{r}_0$ fixed in the laboratory reference frame, demagnetizing tensor first must be evaluated at the position of the observation point relative to the body,
\begin{equation}
  \boldsymbol{\rho}_0(t)=\hat{R}^T(t)\,\mathbf{r}_0 ,
  \label{eq:rho0}
\end{equation}
which, seen from the particle, moves around it [Eq.~(\ref{eq:rho0_circle})]. Then, the components of the field are transformed to the laboratory reference frame, $\mathbf{H}_{\mathrm{lab}}=\hat{R}\mathbf{H}$. This gives Eq.~(\ref{eq:H_lab}), and with $\mathbf{M}=\hat{R}^T\mathbf{M}_{\mathrm{lab}}$ Eq.~(\ref{eq:Nlab}). The outer factors $\hat{R}$ and $\hat{R}^T$ are the usual transformation of a tensor between two coordinate systems, whereas the rotated argument accounts for the motion of the observer relative to the body.

The two factors play different roles in the spectra. The outer factors alone only shift the frequencies of the in-plane components by $\pm f_{\mathrm{rot}}$; the motion of the argument probes the spatial structure of the near field and converts it into higher harmonics of $f_{\mathrm{rot}}$. On the rotation axis the argument does not move, and in the far field the two rotations cancel exactly (Appendix~\ref{app:observation}).

\section{\label{app:observation}Dependence on the observation point}

The selection rules of Sec.~\ref{sec:selection} hold at every observation point, but which of the allowed lines appear with appreciable amplitude depends on $\mathbf{r}_0$.

\emph{Multipole expansion.} Expanding Eq.~(\ref{eq:Psi_def}) in powers of $r'/r$ and using $\int_V x_i'x_j'\,d^3r'=\delta_{ij}Vl_i^2/5$, we obtain in body-frame coordinates
\begin{equation}
  \Psi(\mathbf{r})=\frac{V}{r}+\frac{V}{10\,r^5}\sum_{i}l_i^2\left(3x_i^2-r^2\right)+O\!\left(\frac{Va^4}{r^5}\right);
  \label{eq:Psi_multipole}
\end{equation}
only even orders survive because the ellipsoid is centrosymmetric.

\emph{Far field.} The leading term gives the dipole kernel
\begin{equation}
  \hat{\mathbf{N}}_{\mathrm{ext}}(\mathbf{r})\simeq\hat{D}(\mathbf{r})=\frac{V}{r^3}\left(\hat{1}-3\hat{\mathbf{r}}\otimes\hat{\mathbf{r}}\right),
  \label{eq:dipole_kernel}
\end{equation}
i.e., the field of a point dipole $V\mathbf{M}$. It contains the volume of the body but not its shape, and since it is built only from $\hat{1}$ and $\hat{\mathbf{r}}$, $\hat{R}\hat{D}(\hat{R}^T\mathbf{r}_0)\hat{R}^T=\hat{D}(\mathbf{r}_0)$. The tensor $\hat{\mathbf{N}}^{\mathrm{lab}}_{\mathrm{ext}}$ of Eq.~(\ref{eq:Nlab}) thus reduces to the constant $\hat{D}(\mathbf{r}_0)$, and every field component is a linear combination of the components of $\mathbf{M}_{\mathrm{lab}}$ with constant coefficients. Such a combination creates no new frequencies: the field merely reproduces the harmonics of $\mathbf{M}_{\mathrm{lab}}$, i.e., the lines $|\pm f_{\mathrm{rot}}+kf|$ and $kf$ ($n=\pm1$ and $n=0$), with weights set by the direction of observation.

\begin{figure}[t]
    \centering
    \includegraphics[width=\columnwidth]{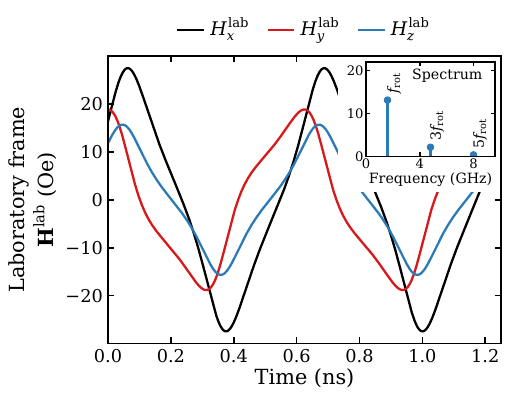}
    \caption{Stray field in the laboratory reference frame at the observation point
    $\mathbf{r}_0=(100,50,30)$~nm, generated by the ellipsoid rotating at
    $f_{\mathrm{rot}}=1.6$~GHz with the magnetization frozen along its long axis,
    $\mathbf{M}=(M_s,0,0)$ in the body-fixed reference frame, shown over two rotation periods.
    The inset shows the Fourier amplitudes of $H_z^{\mathrm{lab}}$ (in Oe). In the absence of
    magnetization dynamics the spectrum consists only of harmonics of $f_{\mathrm{rot}}$, which
    result from the higher multipoles of the nonspherical particle; since $M_z=0$, only the odd
    harmonics, $f_{\mathrm{rot}}$, $3f_{\mathrm{rot}}$, and $5f_{\mathrm{rot}}$, appear
    (Appendix~\ref{app:observation}).}
    \label{fig:5}
\end{figure}

\section{\label{app:frozen} Frozen magnetization}

To isolate the contribution of the particle's mechanical rotation to the stray-field spectrum, we consider the limiting case of frozen magnetization, $\mathbf{M}(t)=\mathrm{const}$ in the body-fixed reference frame. We fix the magnetization along the long axis of the ellipsoid, $\mathbf{M}=(M_s,0,0)$, which is the initial state used in the calculations of Figs.~\ref{fig:2}--\ref{fig:4}. In the presence of the Barnett field this state is not an equilibrium, so freezing it is a model assumption that removes the internal magnetization dynamics. In this case no integration of the equation of motion is needed: the stray field follows directly from Eq.~(\ref{eq:H_lab_reduced}) with constant $\mathbf{M}$, evaluated over one rotation period with the exact external demagnetizing tensor (Appendix~\ref{app:demag}), and the amplitudes of the harmonics are the Fourier coefficients of this periodic signal. Figure~\ref{fig:5} shows the time dependence of the stray field produced by the rotating ellipsoid in the laboratory frame at a rotation frequency of $f_{\mathrm{rot}}=1.6$~GHz. The field varies solely due to the mechanical rotation and has the same period as the particle's rotation. Consequently, its spectrum [inset of Fig.~\ref{fig:5}] contains only harmonics of the rotation frequency. Since $M_z=0$, only the odd harmonics appear, $f_{\mathrm{rot}}$, $3f_{\mathrm{rot}}$, and $5f_{\mathrm{rot}}$, with amplitudes of 13.1, 2.1, and 0.35~Oe; the even harmonics would require a component of the magnetization along the rotation axis (Supplementary Information, Sec.~S3.3). This is in clear contrast to the case with internal magnetization dynamics, for which, at the same rotation frequency, the dominant spectral peak appears at $f_{\mathrm{rot}}-f_c$, and the line at $f_{\mathrm{rot}}$ itself is absent.

%

\clearpage
\onecolumngrid
\makeatletter
\newcommand{\SIpage}[1]{%
  \clearpage\thispagestyle{empty}%
  \noindent\makebox[0pt][l]{%
    \hspace*{-\dimexpr1in+\hoffset+\oddsidemargin\relax}%
    \raisebox{\dimexpr1in+\voffset+\topmargin+\headheight+\headsep+\topskip-\paperheight\relax}[0pt][0pt]{%
      \includegraphics[page=#1,width=\paperwidth,height=\paperheight]{SI.pdf}}}%
  \par\null}
\makeatother
\SIpage{1}
\SIpage{2}
\SIpage{3}
\SIpage{4}
\SIpage{5}
\SIpage{6}
\SIpage{7}
\SIpage{8}
\SIpage{9}
\SIpage{10}
\SIpage{11}
\SIpage{12}

\end{document}